\documentclass{appolb}
\usepackage{graphicx}
\usepackage{url}

\begin{document}
\title{Exclusive and Diffractive Physics in e+p Collisions at the Electron-Ion Collider 
\thanks{Presented at ``Diffraction and Low-$x$ 2026'', Kalamata (Greece), Sept. 6-12, 2026.}
}

\author{Alexander Jentsch (on behalf of the ePIC Collaboration)
\address{Fundamental Interactions and Particles, Brookhaven National Laboratory, Upton, New York 11973, USA}
\footnote{ajentsch@bnl.gov}
}

\maketitle
\begin{abstract}

The measurement of exclusive and diffractive final states is an essential component of the Electron-Ion Collider physics program, providing access to the 3D partonic structure of the proton, the contribution of partonic orbital angular momentum to the proton spin, meson structure, and potential gluon saturation effects. This requires detectors along the hadron beamline to tag and reconstruct the outgoing scattered proton. Here, these detectors are briefly introduced and results from the ePIC Early Science Report for exclusive and diffractive e+p processes using the ePIC simulation framework are presented.

\end{abstract}
  
\section{Introduction}

The study of exclusive final states in e+p deep-inelastic scattering yields access to 3D partonic spatial tomography information for the proton, in addition to other physics topics. These final states are characterized by very low detected particle multiplicity ($\sim$ 3--4 total particles) and a very-forward going scattered proton which gets detected by dedicated instrumentation along the outgoing hadron beamline. 
%The Fourier transform of the cross section in the momentum transfer $t = (p' - p)^{2}$ gives the transverse spatial distribution of the partons. 
The Electron-Ion Collider (EIC) will provide beams of electrons colliding with nuclear species ranging from protons to uranium, with the ability to provide high polarization for electron and proton/light-ion beams. Along with the EIC machine, a state-of-the-art detector apparatus, the electron-Proton and Ion Collider experiment (ePIC)~\cite{ref:ePICDetector}, will be built to take advantage of the EIC machine capabilities. 

As the EIC moves toward construction, the ePIC collaboration can now make concrete projections for the ``early science''~\cite{ref:epicEarlyScience} output from the EIC beam configurations planned for the first $\sim$5 years of operations. For e+p beams, these are 9~GeV electrons on 130~GeV (1.0~fb$^{-1}$) and 275~GeV (2.5~fb$^{-1}$) protons, with both beams polarized. One year at these luminosities already matches or exceeds the HERA lifetime luminosity ($\mathcal{L}_{\rm HERA} \sim 1.0$ fb$^{-1}$), and the kinematic coverage extends well beyond existing HERA, Jefferson Lab, and LHC measurements~\cite{AbdulKhalek:2021gbh, ref:dvcsEIC2025}.

\section{The ePIC Far-Forward Detectors and Simulation Framework}

\begin{figure}[!htb]
\centerline{%
\includegraphics[width=12.5cm]{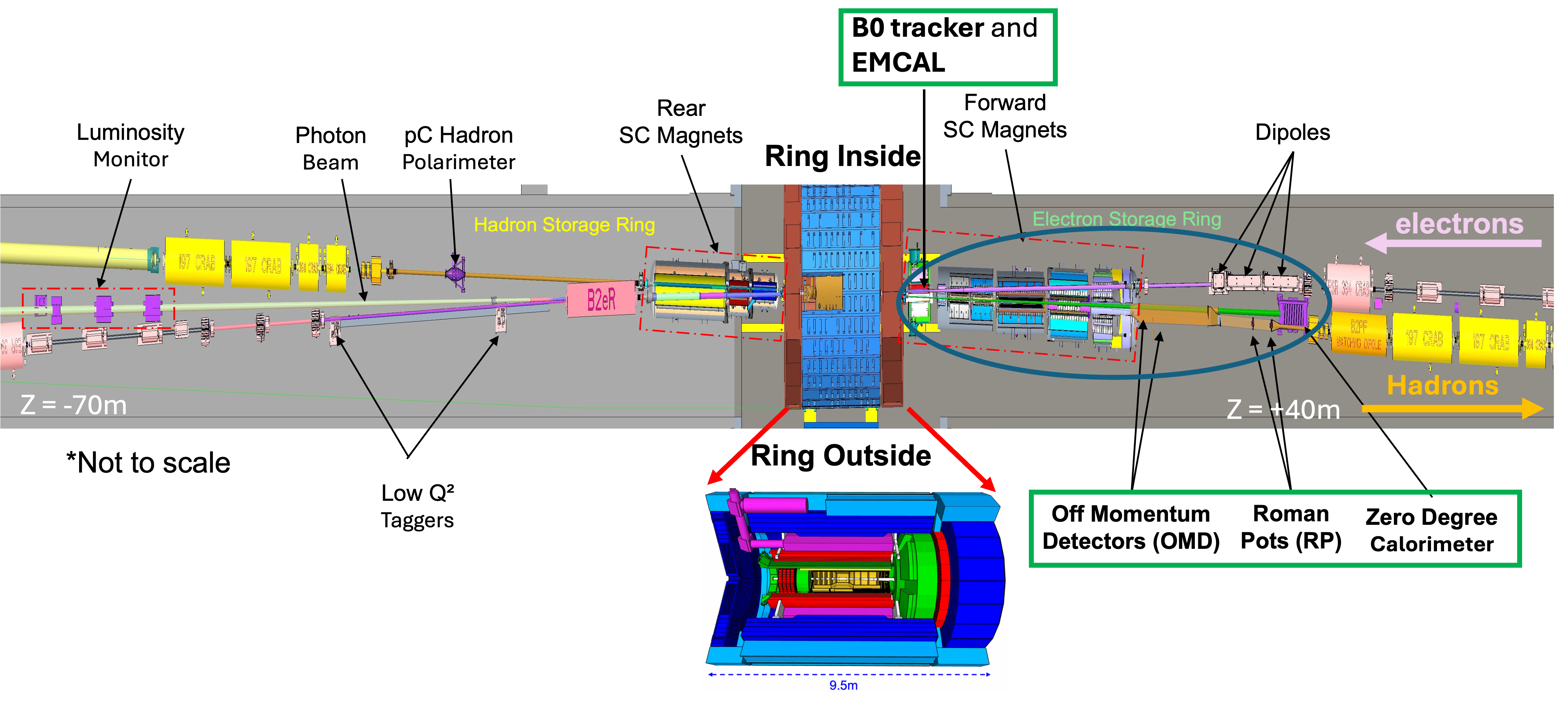}}
\caption{Top-down view of the beamline surrounding the ePIC main detector. The far-forward subsystems are shown on the right side of the drawing.}
\label{fig:ff_fig_1}
\end{figure}

The ePIC far-forward (FF) detector subsystems, shown in Fig.~\ref{fig:ff_fig_1}, are integrated into the outgoing hadron beamline, which intersects the interaction point (IP) at a 25~mrad crossing angle with respect to the electron beam. The B0 detector, a silicon tracker and PbWO$_{4}$ calorimeter embedded in the first (combined-function) dipole magnet downstream of the IP, covers $6 < \theta < 20$~mrad ($\phi$-symmetric only up to 13~mrad). The hadron beam pipe sits in the 5--6~mrad region, which creates a necessary acceptance gap. At $\theta < 5$~mrad, protons scattered with $p\sim p_{beam}$ are tagged $\sim$30~m from the IP by the Roman pots while the off-momentum detectors are optimized for tagging spectator protons from breakup of light nuclei (e.g. deuterons, $^3$He). Neutrons and photons are reconstructed by the zero-degree calorimeter (ZDC) for $\theta < 4$~mrad. All FF tracking detectors use AC-LGAD silicon sensors, while the ZDC uses a PbWO$_{4}$ electromagnetic calorimeter paired with an Fe/scintillator SiPM-on-tile hadronic section to provide both high energy resolution and angular reconstruction for photons and neutrons. An overview of the detector performance requirements is tabulated on a requirements summary page~\cite{ref:epicFFRequirements}. Together with the central detector, these subsystems provide nearly continuous acceptance for $\eta > 4.6$, except for gaps where necessary machine components (e.g. beam pipes) must be placed, or due to the machine optics limiting the small angle ($<$ 1 mrad) acceptance of the Roman pots.

%
%\begin{figure}[!htb]
%\centerline{%
%\includegraphics[width=10.0cm]{acceptance_fig_1.png}}
%\caption{Left: schematic of the ePIC far-forward detector subsystems along the outgoing hadron beamline. Right: acceptance for protons from 275~GeV beams as a function of generated pseudorapidity, for the central detector, B0 tracker, and Roman pots.}
%\label{fig:acceptance_fig_1}
%\end{figure}
%

\section{Results from Early Science Studies at ePIC}

The results presented here represent a snapshot of the studies performed in ePIC recently for the Early Science program. All results come from the common ePIC simulation framework~\cite{ref:epicDD4HEP, ref:epicSoftwareDocs} (DD4hep geometry, GEANT4~\cite{GEANT4} simulation, EICrecon reconstruction), with beam effects (e.g. angular divergence, bunch length, etc.) applied. The ePIC simulations are centrally produced via monthly campaigns to ensure regular benchmarking to track performance against changes in the geometry or reconstruction algorithms. All presented results note the beam energy configuration and assumed integrated luminosity to provide realistic statistical uncertainties.

\subsection{Deeply Virtual Compton Scattering} \label{sec:DVCS}

\begin{figure}[!htb]
\centerline{%
\includegraphics[width=13cm]{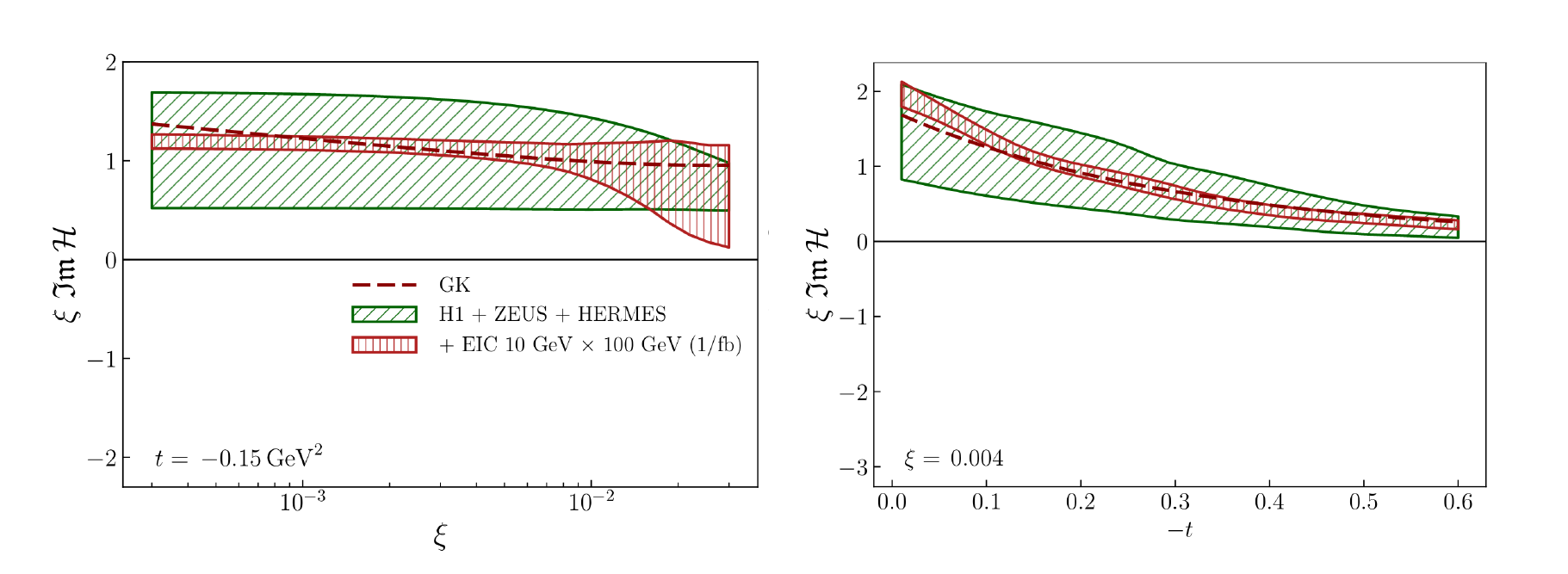}}
\caption{Plots showing the reduction in uncertainties on the Compton Form Factor $\mathrm{Im}\,\mathcal{H}$ for $10\times100$ GeV with $1~\mathrm{fb}^{-1}$ of integrated luminosity at the EIC, as a function of $\xi$ (left) and $-t$ (right). This figure is reproduced from~\cite{ref:epicEarlyScience}.}
\label{fig:DVCS_fig_1}
\end{figure}

Deeply Virtual Compton Scattering (DVCS), $e+p \rightarrow e' + p' + \gamma$, constrains quark Generalized Parton Distributions (GPDs) via extraction of Compton Form Factors (CFFs). Initial EIC studies used the MILOU generator~\cite{ref:milouGenerator, ref:dvcsEIC2013} and were extended in a hybrid study~\cite{ref:dvcsEIC2025} with the EpIC generator~\cite{Aschenauer:2022aeb} providing input events for full simulation of the far-forward proton reconstruction, and parametrized electron/photon reconstruction. Figure~\ref{fig:DVCS_fig_1} shows that even with an integrated luminosity of 1~fb$^{-1}$ for $10\times100$ GeV collisions (similar to the expected luminosity for $9\times130$ GeV collisions), the EIC data would substantially reduce the uncertainties on the CFF $\mathrm{Im}\,\mathcal{H}$ compared to the existing H1, ZEUS, and HERMES data. The study is now being repeated with the full ePIC simulation chain, and will be extended to include spin asymmetries with polarized protons.

\subsection{Exclusive $\pi^{0}$ Production}

\begin{figure}[!htb]
\centerline{%
\includegraphics[width=13.0cm]{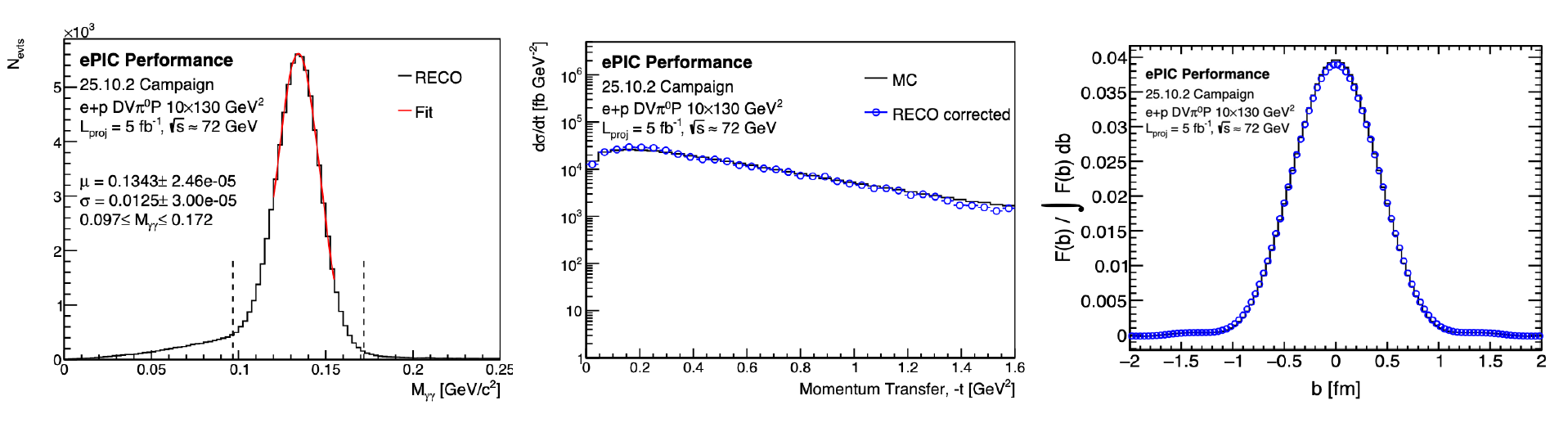}}
\caption{ePIC performance plots for $10\times130$ GeV with 5 fb$^{-1}$ showing the $\pi^{0} \rightarrow \gamma + \gamma$ invariant mass (left), $t$-dependent cross section (middle), and impact parameter distribution (right) extracted via Fourier transform of the $t$-distribution. }
\label{fig:pi0_fig_1}
\end{figure}

Exclusive $\pi^{0}$ production probes chiral-odd GPDs (quark helicity flip), and is complementary to DVCS, in which helicity-flip contributions are suppressed. Recent work has shown that a longitudinal target-spin asymmetry in this channel is sensitive to the quark orbital angular momentum contribution to the proton spin~\cite{ref:pi0QuarkOAM}, which is still experimentally unconstrained. The ePIC Early Science study~\cite{ref:pi0AnalysisNote} of the $\pi^{0} \rightarrow \gamma\gamma$ channel (Fig.~\ref{fig:pi0_fig_1}), using events from the EpIC generator~\cite{Aschenauer:2022aeb}, shows a clean $\pi^{0}$ peak, accurate recovery of the corrected $t$-distribution, and the extracted impact-parameter distribution via Fourier transform of the $t$-distribution. Asymmetry measurements with longitudinally polarized protons are the next step, as with the DVCS study in Subsec.~\ref{sec:DVCS}.

\subsection{Exclusive $J/\psi$ Production}

\begin{figure}[!htb]
\centerline{%
\includegraphics[width=12.5cm]{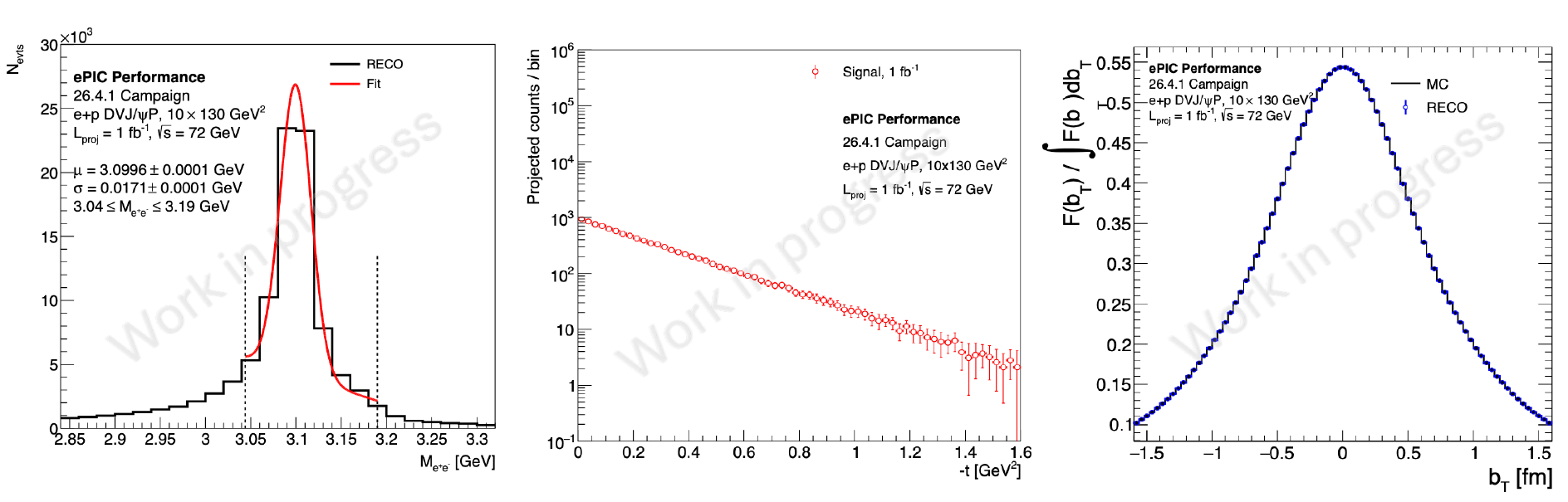}}
\caption{ePIC performance plots for exclusive $J/\psi \rightarrow e^{+}e^{-}$ production at $10\times130$~GeV with 1~fb$^{-1}$: reconstructed invariant mass (left), projected $-t$ distribution (middle), and transverse spatial distribution obtained via Fourier transform (right).}
\label{fig:jpsi_fig_1}
\end{figure}

Exclusive $J/\psi$ production provides clean access to the poorly constrained spatial distribution of gluons in the proton. The $e + p \rightarrow e' + p' + J/\psi (\rightarrow e^{+}e^{-})$ final state is simulated using the lAGer generator~\cite{ref:lAGer}, and then fully reconstructed by combining the central detector $J/\psi \rightarrow e^{+}e^{-}$ reconstruction with the $t$-distribution measured by the scattered protons in the Roman pots (see Fig.~\ref{fig:jpsi_fig_1}). The study here is for $10 \times 130$ GeV and an integrated luminosity of $1\ \rm{fb}^{-1}$, consistent with expectations during the Early Science period. These preliminary results demonstrate the reach of the ePIC detector and its potential access to gluon tomography. A full assessment of expected statistics across various $(x, Q^{2})$ bins is currently underway.

\subsection{Pion Form Factor and Kaon Structure}

\begin{figure}[!t]
\centerline{%
\includegraphics[width=12.5cm]{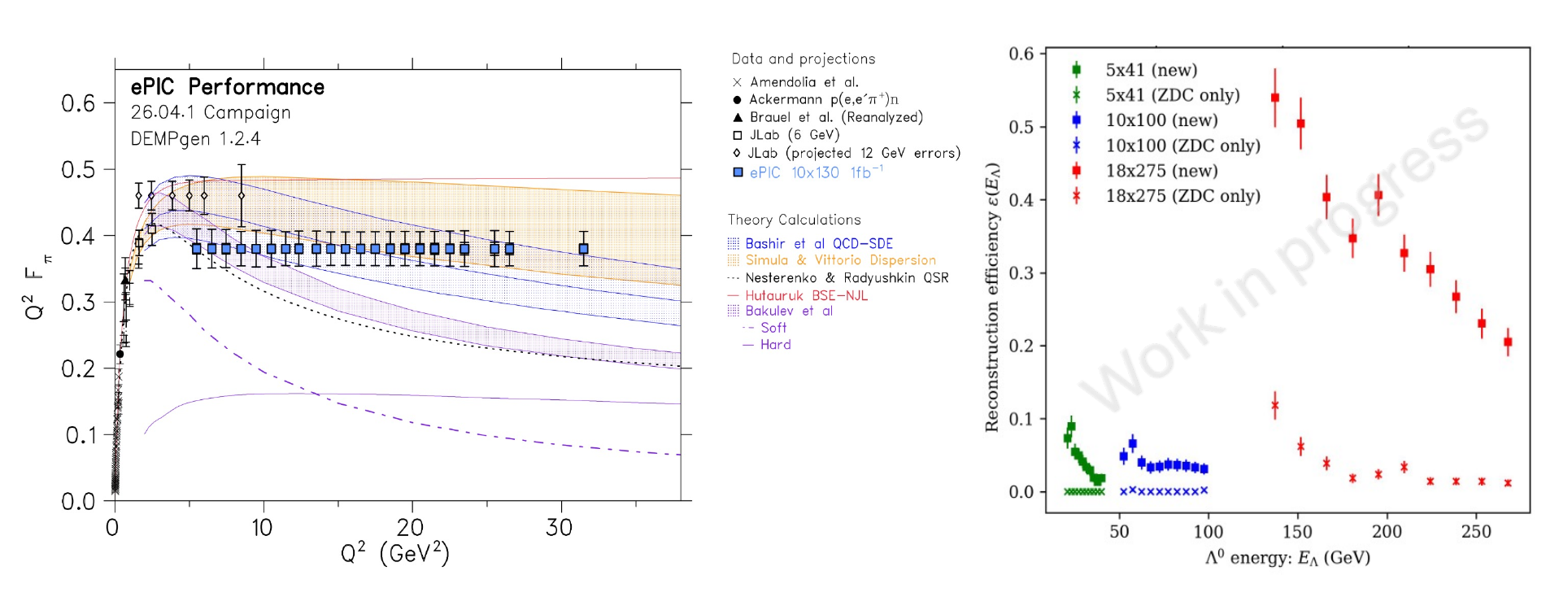}}
\caption{Projected ePIC measurement of $Q^{2}F_{\pi}$ for $10\times130$~GeV and 1~fb$^{-1}$, compared with existing data and theory calculations (left) and reconstruction efficiency for $\Lambda$ baryons from the Sullivan process as a function of $\Lambda$ energy for three beam energy configurations (right).}
\label{fig:pion_kaon_fig_1}
\end{figure}

The charged pion form factor, $F_{\pi}$, can be measured via exclusive $e + p \rightarrow e' + n + \pi^{+}$ events. At small $-t$, the pion pole dominates the longitudinal cross section, $d\sigma_{L}/dt \propto -tQ^{2}\,g^{2}_{\pi NN}(t)\,F^{2}_{\pi}(Q^{2},t)/(t-m^{2}_{\pi})^{2}$, and this measurement requires reconstruction of the scattered electron and $\pi^{+}$ in the main detector, and the neutron in the ZDC~\cite{ref:pionFFAnalysisNote}. The ePIC projections, obtained with the DEMPgen generator~\cite{ref:dempGen}, are shown in Fig.~\ref{fig:pion_kaon_fig_1} (left) and drastically extend the kinematic reach of existing data while overlapping with available data at low $Q^{2}$.

Kaon structure can be probed via the Sullivan process, where the electron scatters from the kaon cloud of the proton (the nearby kaon pole dominates at small $-t$~\cite{ref:kaonOffShell}), leaving a recoiling $\Lambda$ with kinematics similar to the scattered protons discussed above. The recoiling $\Lambda$ is boosted far forward and decays to $p\pi^{-}$ ($\sim$65\%) or $n\pi^{0}$ ($\sim$35\%), requiring the B0, Roman pots, and ZDC working together to cover the different decays (efficiency in Fig.~\ref{fig:pion_kaon_fig_1}, right). Stringent constraints on kaon structure models will need the highest energies and luminosities beyond the ePIC Early Science program.

\subsection{Exclusive $\Upsilon$ Photoproduction and Inclusive Diffraction}

\begin{figure}[!t]
\centerline{%
\includegraphics[width=12cm]{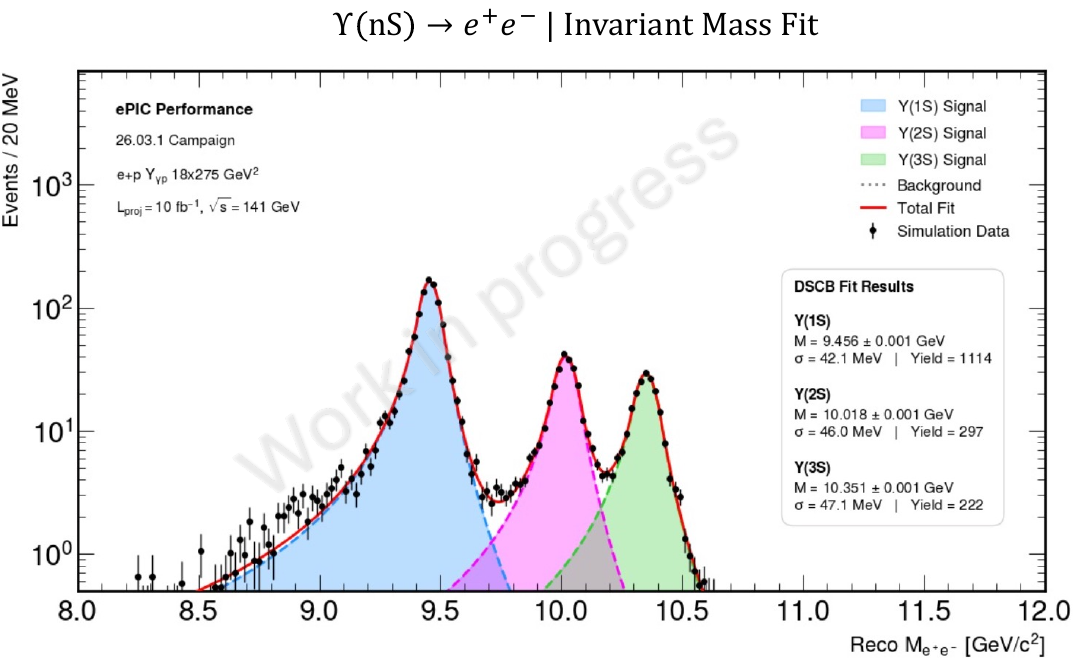}}
\caption{ePIC simulations of $\Upsilon (1S, 2S, 3S) \rightarrow e^{+}e^{-}$ invariant mass showing the $\Upsilon(nS)$ states for $18\times275$~GeV and 10~fb$^{-1}$.}
\label{fig:ups_fig_1}
\end{figure}

Exclusive $\Upsilon$ photoproduction provides access to gluon dynamics, with the hard scale supplied by the large $\Upsilon$ mass. ePIC can enable differential measurements of the $\Upsilon(1S,2S,3S)$ states (Fig.~\ref{fig:ups_fig_1}), in $W_{\gamma p}$ and $|t|$, while opening up the threshold region and electroproduction, although this requires higher luminosity and the full EIC energy.

\begin{figure}[!t]
\centerline{%
\includegraphics[width=12cm]{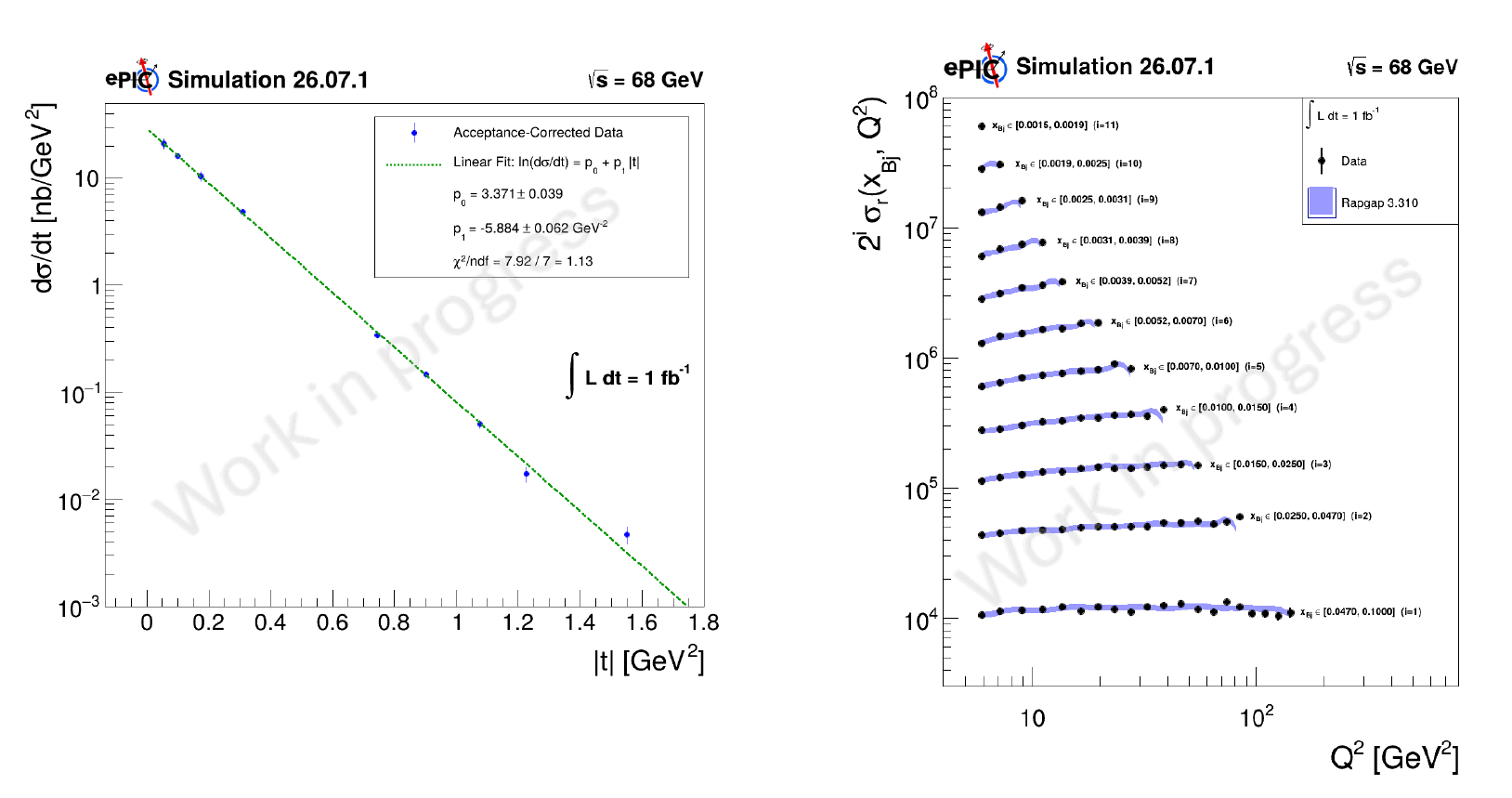}}
\caption{ePIC simulations using RAPGAP~\cite{Jung:1993gf} for inclusive diffraction in e+p at $\sqrt{s} = 68$~GeV with 1~fb$^{-1}$ for acceptance-corrected $d\sigma/dt$ (left) and the $(x, Q^{2})$ reach and uncertainties for the extracted cross-sections (right).}
\label{fig:diff_fig_1}
\end{figure}

Inclusive diffractive events, $e + p \rightarrow e' + X + p'$, with the intact proton detected in the FF detectors, constrain diffractive parton distribution functions (Fig.~\ref{fig:diff_fig_1}). Comparing diffractive cross sections in e+p and e+A, e.g. via $R^{A}_{\mathrm{diff}} = F^{D}_{2,A}/(A \cdot F^{D}_{2,p})$, provides an important additional experimental handle on potential gluon saturation effects via suppression in e+A relative to e+p.

\section{Summary and Outlook}

Full-simulation studies show that ePIC, with its integrated far-forward detectors and the EIC Early Science polarized proton beams and broad center of mass energy reach, will deliver powerful capabilities for nucleon tomography, spin physics, and meson structure. As many analyses will be systematics-limited, current work focuses on beam effects, acceptance, and realistic backgrounds. Other topics not discussed in these proceedings include timelike Compton scattering and new-physics searches~\cite{Balkin:2025zxx}. 

\bibliographystyle{unsrt}
{\small
\bibliography{reference}
}

\end{document}